\documentclass[fleqn,11pt]{wlscirep}
\usepackage{multirow}
\usepackage{wrapfig}
\usepackage{float}
\usepackage{tabularx}
\usepackage[title]{appendix}
\usepackage{booktabs}
\usepackage[T1]{fontenc}
\usepackage{makecell}
\usepackage{graphicx}
\usepackage[permil]{overpic}
\newcommand{\panelnotation}[5]{%
  \put(#1,#2){\makebox(0,0){\begingroup\setlength{\fboxsep}{0pt}%
  \colorbox[HTML]{#4}{\makebox(#3,21){\fontsize{7}{8}\selectfont #5}}\endgroup}}}
\usepackage{subfig}
\usepackage{siunitx}
\usepackage{hyperref}
\usepackage{lineno}
\usepackage{changes}
\usepackage{url}

\title{Daily mobility reveals urban knowledge exposure beyond spatial opportunity}

\author[1,2,*]{Yuan Liao}
\author[1]{Philipp Stark}
\author[1]{Ola Hall}
\author[1]{Markus Grillitsch}
\affil[1]{Department of Human Geography, Lund University, Lund, Sweden}
\affil[2]{Department of Architecture and Civil Engineering, Chalmers University of Technology, Gothenburg, Sweden}
\affil[$*$]{Corresponding author: \href{mailto:yuan.liao@chalmers.se}{yuan.liao@chalmers.se}.}

\begin{abstract}
Knowledge exchange is a key mechanism underlying urban agglomeration, yet the knowledge environments workers encounter are typically inferred from static co-location rather than their daily movements. 
Here, we measure mobility-based knowledge exposure by combining app-based GPS data from Sweden in 2019 with administrative registers in 2020 to estimate the industry profiles of workers and the places they visit.
Focusing on work-related visits beyond workers' own workplaces, we compare observed exposure with the opportunities available at nearby employment locations. 
The analysis covers 11,728 devices and 1,174 destinations across manufacturing, ICT, finance, and professional, scientific and technical activities. 
We find that daily mobility creates broad but selective exposure, with 84.0\% occurring across major industry sectors. 
Skill relatedness and input–output connectedness are positively associated with deviations in exposure from nearby employment-based expectations.
Mobility also reshapes the geography of knowledge exposure: across three measures of industry connectedness, 58–63\% of the most highly connected destinations are not among those ranked highest by spatial opportunity. 
These findings reveal substantial differences between the knowledge environments available through geographical proximity and those reached through daily mobility. 
Our framework offers a new way to measure opportunities for knowledge exchange, providing a foundation for future research on how such exposure translates into interaction, learning, and innovation.
\end{abstract}

\begin{document}

\flushbottom
\maketitle
\thispagestyle{empty}

\section*{Highlights}
\begin{itemize}
\setlength{\itemsep}{0pt}
\item GPS data and registers estimate potential knowledge exposure during work visits.
\item Across 1,174 destinations, 84\% of exposure spans different industry sectors.
\item Exposure deficits tend to be smaller for industries with stronger skill ties.
\item Spatial rankings miss 58--63\% of top-quintile destinations by connected exposure.
\end{itemize}


\section*{Introduction}
Knowledge exchange is often treated as the key micro-foundation for urban agglomeration economies and innovation~\cite{duranton2004micro,sanchezmoral2026diffusion}.
Cities bring together skilled workers, specialised firms, and different kinds of expertise, creating more opportunities for knowledge generation, diffusion, and accumulation~\cite{duranton2004micro,storper2004buzz}.
Despite being well-theorised, the micro-foundation remains empirically elusive.
As recent work on intra-urban knowledge diffusion argues, urban economies are not merely containers for innovative people and firms; they are infrastructures through which interaction occurs~\cite{sanchezmoral2026diffusion}.
Its closest evidence still observes the location of knowledge-bearing environments, not the contacts and activity spaces through which knowledge-bearing environments are encountered. \par

Proximity theory suggests that geographical closeness can facilitate such exchanges, but physical proximity alone is insufficient.
First, meaningful learning also depends on the cognitive~\cite{frenken2007related}, social~\cite{sanchezmoral2026diffusion}, and organisational relationships between actors~\cite{giuliani2005micro,boschma2005proximity}. 
Second, much of the empirical evidence on knowledge proximity relies on where workers and firms are located, rather than where and with whom they actually interact. 
Such place-based measures capture opportunities for knowledge exchange but overlook how workers' daily mobility shapes the knowledge they may encounter. 
Because knowledge exchange depends on interaction rather than co-location alone, understanding innovation requires moving beyond spatial proximity to examine the knowledge environments that workers may encounter through their daily activities. \par

Researchers have used digital traces to study socio-spatial segregation~\cite{moro2021mobility,nilforoshan2023human}, commuting and labour-market geography~\cite{martinez2025assessing}, epidemic exposure~\cite{chang2021mobility}, urban park use~\cite{jay2022parks} and daily rhythms of urban activity~\cite{guller2024rhythm}.
These studies share a common move: they replace the static residential or workplace location with the activity space --- the set of places a person regularly reaches.
However, activity-space measures remain rare for knowledge diffusion studies.
One study uses smartphone geolocations to estimate face-to-face meetings between Silicon Valley firms and links those meetings to patent citations~\cite{atkin2022returns}.
The value of observed encounters lies in their ability to capture the interactions through which ``urban buzz'' is theorised to facilitate knowledge exchange. \par

Yet it remains unclear whether mobility-based knowledge exposure reveals economically meaningful connections beyond static co-location, and how these connections inform our understanding of the micro-foundations of knowledge exchange. 
Three challenges stand in the way.
First, despite their broad population and geographical coverage, digital traces like app-based GPS data reveal little about users' knowledge backgrounds, such as their education, occupation, industry, or skills.
Direct linkage to identified individuals would close the gap but is not an acceptable basis for measurement, since mobility traces are highly re-identifiable~\cite{demontjoye2013unique,rocher2019estimating}.
Second, conventional point-of-interest tagging of stops inferred from app-based GPS data identifies amenity categories~\cite{huang2023reconstructing} but rarely distinguishes the knowledge content of visited places, and in particular cannot reliably separate work-related activities from incidental ones.
Third, it is unclear how knowledge-tagged origins and destinations, i.e., the realised mobility signal, can be separated from the static spatial proximity that has long dominated agglomeration evidence.
High exposure to engineering companies near a firm may reflect realised urban buzz, but it may equally reflect the fact that such destinations are simply nearby and large. \par

We address these three challenges by combining activity spaces derived from app-based GPS data in Sweden with administrative registers through profiles rather than identities.
First, each device is given a probabilistic industry profile drawn from comparable register-observed workers near its home and workplace, attaching a knowledge identity without ever identifying the user.
Second, we characterise each destination by the industries of registered workplaces in the visited 250\,m cell. We restrict the analysis to work-related visits outside the device's own workplace.
Third, a geography-preserving null replaces each realised visit with a nearby, similarly attractive alternative destination. 
This comparison tests whether observed destination choices add information beyond nearby workplace opportunities, while holding the visiting devices, their inferred profiles and visit weights fixed.
Together, these steps provide a measure of the knowledge environments that workers may reach through work-related activities. \par

Beyond measuring daily knowledge exposure, an important question is what forms of economic connectedness this exposure reflects. 
We examine three complementary dimensions of inter-industry connectedness. 
First, skill relatedness is inferred from worker flows, reflecting transferable capabilities between industries~\cite{neffke2013skill}. 
Second, occupational similarity is measured using the occupational composition of the national workforce, capturing similarities in the types of work and expertise that industries rely on~\cite{curuk2017inter}. 
Third, production linkages are derived from input–output relationships, reflecting economic connections through the supply of goods and services~\cite{ellison2010causes}. 
Together, these dimensions provide complementary perspectives on inter-industry connectedness, allowing us to examine the economic structure of mobility-based knowledge exposure. 
These existing measures describe relationships between industries, whereas our exposure measure describes how inferred industry backgrounds are connected to destination industries through observed work-related visits. 
We therefore investigate both where the new measure corresponds to established relationships and where it captures a distinct mobility dimension. \par

In summary, we operationalise one aspect of urban buzz as a national-scale device-based measure of opportunities for knowledge exposure, observed through daily mobility, examined across dimensions of economic connectedness, and benchmarked against spatial opportunity. 
Applied to Swedish urban environments dominated by knowledge-intensive private sectors, we find that daily mobility creates broad but selective exposure to economically connected industries, extends beyond what geographical proximity alone would predict, and reveals a distinct geography of knowledge exposure overlooked by static measures.

\section*{Results}
The results distinguish the construction of mobility-based exposure from evidence of what it adds.
We first describe the industry profiles and exposure connections derived from daily visits.
We then compare the resulting industry network with independently constructed measures of economic connectedness, before testing its departure from nearby spatial opportunity and examining the consequences for destination rankings.
These comparisons address different validity aspects of the proposed knowledge-exposure measure.

\subsection*{From urban agglomeration to knowledge exposure}

\begin{figure}[!ht]
\centering
\begin{overpic}[width=0.9\textwidth]{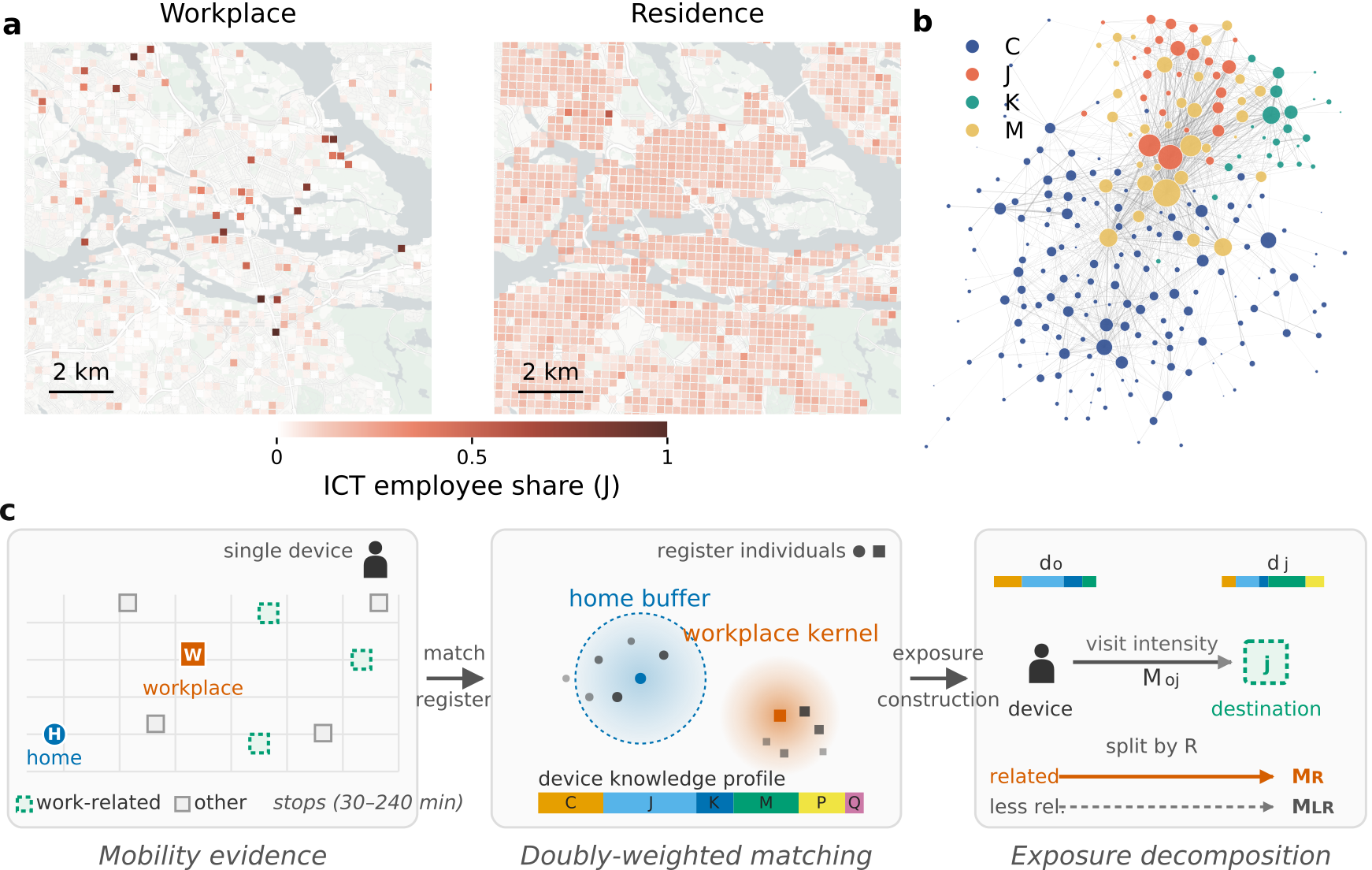}
\panelnotation{766}{224}{35}{FAFAFA}{$p_d$}
\panelnotation{931}{224}{35}{FAFAFA}{$p_c$}
\panelnotation{923}{151}{16}{FAFAFA}{\textcolor[HTML]{009E73}{$c$}}
\panelnotation{846}{138}{48}{FAFAFA}{$A_{dc}$}
\panelnotation{754}{68}{81}{FAFAFA}{\sffamily\fontsize{6}{7}\selectfont\textcolor[HTML]{D55E00}{R-weighted}}
\panelnotation{754}{46}{81}{FAFAFA}{\sffamily\fontsize{6}{7}\selectfont\textcolor[HTML]{555555}{Less related}}
\panelnotation{957}{68}{48}{FAFAFA}{\textcolor[HTML]{D55E00}{$A^R_{dc}$}}
\panelnotation{957}{46}{48}{FAFAFA}{\textcolor[HTML]{555555}{$A^{\mathrm{LR}}_{dc}$}}
\end{overpic}
\caption{\textbf{Measuring mobility-mediated knowledge exposure.}
\textbf{a}, ICT (SNI07 section J) employment shares by workplace (left) and residence (right) in 250\,m cells in central Stockholm. Basemap \textcopyright{} OpenStreetMap contributors and \textcopyright{} CARTO.
\textbf{b}, The 1,500 strongest worker-flow links between industries in sections C, J, K and M.
Nodes represent five-digit SNI07 industries. Node size indicates in-strength and colour indicates SNI07 section.
\textbf{c}, Home and workplace proximity and employer size determine the weights assigned to register candidates for each device. The device and destination profiles $p_d$ and $p_c$ determine how weighted visits $A_{dc}$ split into relatedness-weighted exposure $A^R_{dc}$ (including same-industry exposure) and the less-related remainder $A^{\mathrm{LR}}_{dc}$.}
\label{fig:fig1r}
\end{figure}

The composition of knowledge in urban places varies sharply across space.
Fig.~\ref{fig:fig1r}a illustrates this for central Stockholm, where the share of information and communication (ICT, section J) workers per cell differs markedly between workplace and residence geographies: workplace ICT concentrations cluster in a few inner-city nodes, while residential ICT shares are far more dispersed.
Static co-location therefore captures only one layer of the knowledge environment; the work-related activity-space connections workers make during the working day can reconfigure who is exposed to what knowledge. 
Yet, individuals' exposure to knowledge is not random; they seek sources of knowledge identified as relevant, and which they can absorb~\cite{cohen200039}. 
If knowledge is very similar to what an individual already knows, it offers limited opportunities for new learning or the generation of novel ideas.
If knowledge is very different, it is difficult for individuals to identify its relevance or to absorb it. 
It is well established that related knowledge, in terms of medium distance to existing knowledge, will be structurally preferred for engaging in learning processes. 
Hence, the structure unveiled by individuals' activity spaces may show a tendency towards related knowledge~\cite{boschma2005proximity}.
We quantify this relatedness using inter-industry worker flows observed during 2019–2020 (Fig.~\ref{fig:fig1r}b), following the skill-relatedness measure~\cite{neffke2013skill} (see the section ``Skill-relatedness matrix'' of the Methods). 
Besides skill-relatedness, the knowledge exposure is also compared against the other two networks of economic connectedness: occupational similarity and Product IO (see the section ``Occupational and Product IO connectedness'' of the Methods). \par

To measure knowledge exposure in people's daily work-related activity space, we assign each mobile device a probabilistic knowledge profile by matching it to register-observed workers with comparable home and workplace locations (Fig.~\ref{fig:fig1r}c; see the Methods section).
The resulting cohort contains 11,728 devices, each carrying a weighted five-digit SNI07 industry probability vector representing their knowledge profile.
Every 250\,m destination cell visited during work-related stops is likewise characterised by the employment-weighted industry composition of its registered workplaces.
Every device--destination visit produces an exposure edge whose knowledge content is decomposed using the skill-relatedness matrix $R$ into same-domain, related cross-domain, and less-related components (see Equations~\ref{eq:exp-same-R}--\ref{eq:exp-decomp} in the Methods).
This decomposition describes the cognitive content of observed mobility-driven knowledge exposure.
We focus on knowledge-intensive destination cells whose dominant industry belongs to one of four private knowledge-intensive sections---manufacturing~(C), information and communication~(J), financial and insurance activities~(K), or professional, scientific and technical activities~(M)---with a top-industry employment share of at least 30\% and at least three visiting devices.
This yields 1,174 destination cells hosting 420,344 workers from 12,974 workplaces. \par

\subsection*{Workers are connected to related and economically structured knowledge}
After measuring knowledge exposure, we explore what forms of economic connectedness this exposure reflects.
Skill relatedness, which reflects worker transitions between industries, represents only one dimension of connectedness.
Daily mobility also brings together workers from industries linked through other forms of economic relationships such as occupational similarity and input–output (IO) relationships (see the section ``Occupational and Product IO connectedness'' of the Methods). 
This section assesses the extent to which mobility-based exposure reflects different dimensions of inter-industry connectedness. \par

\begin{figure}[!htp]
\centering
\begin{overpic}[width=0.86\textwidth]{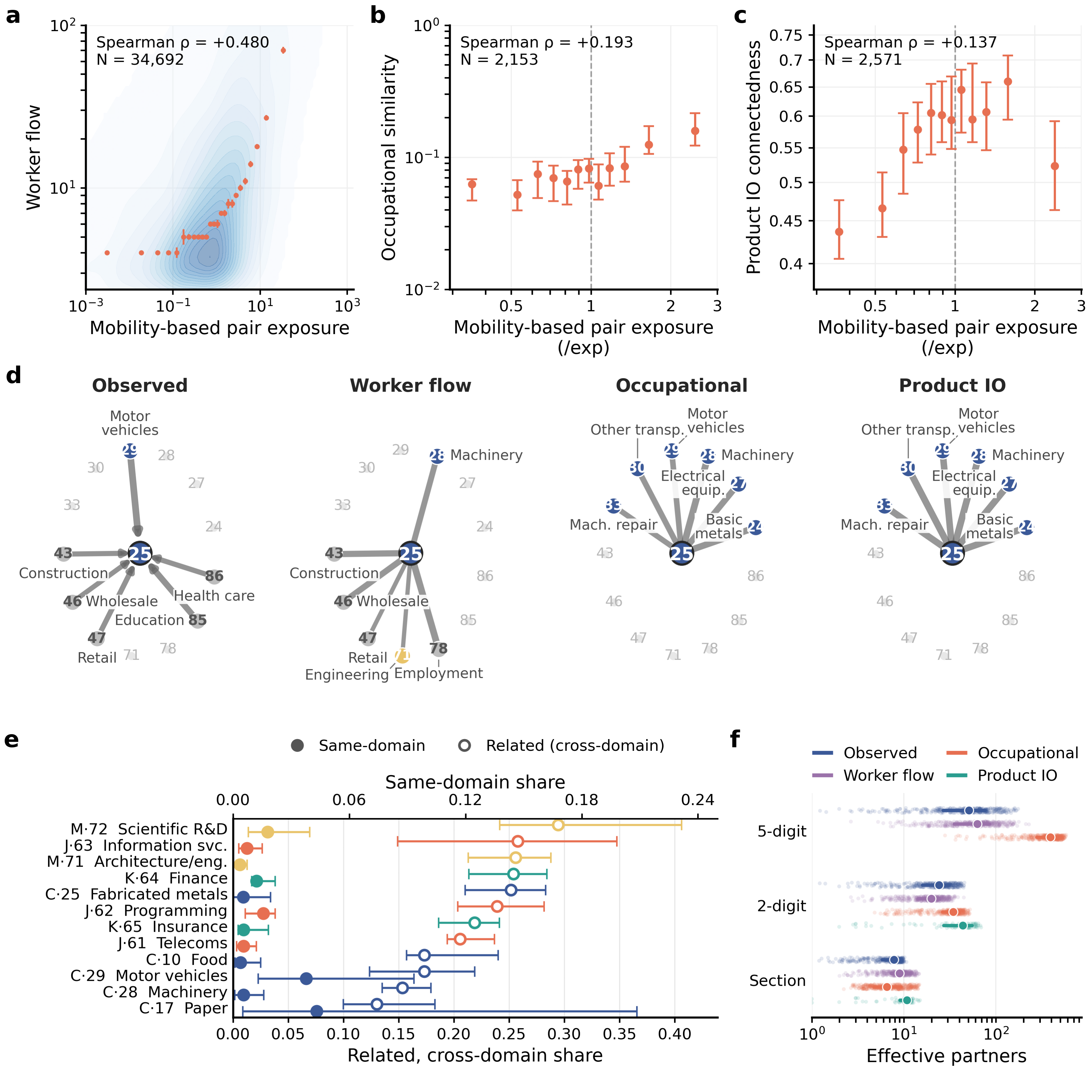}
\end{overpic}
\caption{\textbf{Knowledge exposure via work-related activities.}
\textbf{a}, Knowledge exposure vs. worker flows for 34,692 five-digit SNI07 industry pairs with positive values in both networks.
Shading shows pair density. 
Points show medians in 25 equal-frequency exposure bins and bars show one bootstrap standard error on the log scale.
\textbf{b,c}, Occupational similarity (\textbf{b}) and Product IO connectedness (\textbf{c}) vs. the directed exposure ratio for two-digit divisions. 
Dashed lines mark equality with fitted exposure. 
Points show medians in 12 equal-frequency bins of the log ratio.
\textbf{d}, Six strongest positive connections to fabricated metal products (SNI 25) in each network. 
Observed exposure $M_{i,25}$ runs from division $i$ to division 25. 
Edge widths are normalised within networks.
\textbf{e}, Median destination shares for the 12 CJKM divisions with the most exposure. 
Filled points show same-domain shares (top axis) and open points show related cross-domain shares (bottom axis). 
Bars show 95\% bootstrap intervals (1,000 resamples).
\textbf{f}, Effective partners by destination resolution. 
Points mark medians and horizontal lines span the interquartile range. 
Product IO is available only for divisions and sections.}
\label{fig:fig2}
\end{figure}

For each origin industry, we measured the diversity of its destination partners and compared the observed linkages via knowledge exposure with worker-flow network, occupational, and Product IO networks (Fig.~\ref{fig:fig2}).
Fig.~\ref{fig:fig2}a shows that the mobility-based exposure network for this knowledge-intensive cohort is moderately correlated with the worker-flow structure in Fig.~\ref{fig:fig1r}b ($\rho=0.480$, $p<0.001$).
The worker-flow structure captures changes in individual workplaces from one year to the other based on register data. 
This suggests partial alignment between industry connections revealed by daily work-related mobility and those revealed by job switches.
For this comparison, we sum weighted exposure in both directions without applying the skill-relatedness matrix $R$.
We observe weaker positive correlations between mobility-based pair exposure (normalised by fitted exposure) and occupational similarity ($\rho=0.193$, Fig.~\ref{fig:fig2}b) and Product IO connectedness ($\rho=0.137$, Fig.~\ref{fig:fig2}c). \par

The top industry partners differed across the four networks (Fig.~\ref{fig:fig2}d), indicating that they represent related but non-interchangeable dimensions of economic connection.
Across the knowledge-intensive cohort (CJKM), related cross-domain exposure substantially exceeds same-domain exposure (Fig.~\ref{fig:fig2}e).
The median share of related cross-domain exposure across destinations was 0.29 (95\% bootstrap CI, 0.24--0.41) for scientific research and development (M72) and 0.15 (95\% bootstrap CI, 0.13--0.18) for machinery (C28).
Daily mobility thus produces structured exposure to related, cross-domain knowledge~\cite{boschma2005proximity,frenken2007related}, rather than reproducing the surrounding industrial mix at workers' working environment (same-domain). \par

Mobility nevertheless reached a broad set of destination industries (Fig.~\ref{fig:fig2}f).
Here, we define effective partners as the number of destination industries that would produce the same level of exposure diversity if exposure were distributed equally among them. 
For example, equal exposure to 10 industries yields 10 effective partners, whereas exposure concentrated in just a few industries results in a lower number (see Equation~\ref{eq:learning-diversity} in the Methods).
Across 358 five-digit origins, the median linkages contained 51.1 effective partners (interquartile range, 26.6--76.4), or 24.1 divisions and 7.8 SNI sections after aggregation.
Yet this breadth was selective: 84.0\% of exposure crossed SNI sections, but every origin had fewer effective partners than expected from its origin and destination exposure totals.
The exposure-weighted deficit was 104 effective partners, while within-manufacturing and within-professional-services exposure reached 2.08 and 1.43 times their respective expectations.
Moreover, 36.6\% of exposure occurred on links with positive worker-flow relatedness, including same-industry links.
This suggests that the connectedness of industries through daily work mobility is economically structured, while the strength and direction of these associations differ across skill relatedness, Product IO, and occupational similarity.

\subsection*{Daily mobility reveals structured knowledge exposure beyond nearby opportunity}

\begin{figure}[!ht]
\centering
\begin{overpic}[width=0.9\textwidth]{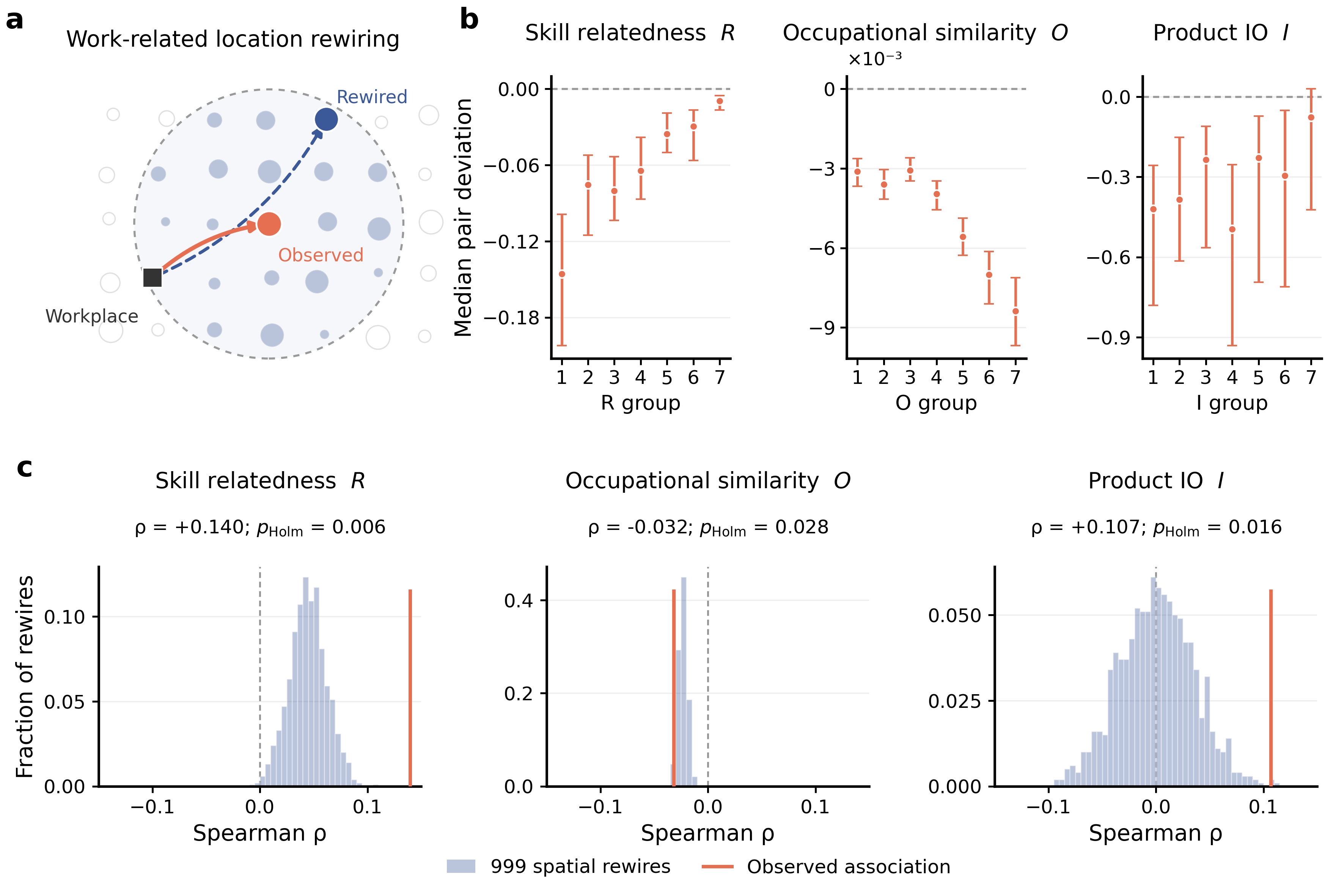}
\put(345,501){\makebox(0,0){\rotatebox{90}{\begingroup\setlength{\fboxsep}{0pt}\colorbox{white}{\makebox(238,20){\sffamily\fontsize{7}{8}\selectfont Median pair deviation $\Delta_{ij}$}}\endgroup}}}
\end{overpic}
\caption{\textbf{Industry-pair exposure deviations from spatial expectations vary with economic connectedness.}
\textbf{a}, Spatial-opportunity rewire null for one visit: the realised destination is compared with the $K=20$ nearest employment-weighted candidate cells, excluding the device's own workplace.
\textbf{b}, Median pair deviation $\Delta_{ij}$ by skill relatedness $R_{ij}$, occupational similarity $O_{ij}$, and Product IO connectedness $I_{ij}$. 
Bars show 95\% bootstrap percentile intervals (1,000 resamples per group). 
Each group excludes pairs with $\Delta_{ij}=0$, but retains pairs with zero observed and positive expected exposure.
\textbf{c}, Observed associations between connection measures and spatial deviation compared with randomised networks, using all eligible pairs for each measure, including zero deviations.
Blue histograms show correlations from 999 network rewiring simulations, while coral lines indicate observed values.}
\label{fig:fig3}
\end{figure}

We have shown that workers are connected to related and economically structured knowledge in their work-related activities (Figs.~\ref{fig:fig1r}--\ref{fig:fig2}); these findings could arise simply because related industries are located near one another.
To test whether realised work-related activities add information beyond this spatial opportunity, we designed a null model where each observed visit was rewired to one of the 20 nearest eligible destination cells, sampled in proportion to workplace employment and excluding the device's own workplace (Fig.~\ref{fig:fig3}a).
For the industry-pair analysis, the expected exposure under this local null is evaluated from the employment-weighted candidate destinations, with rewired networks used to assess the observed associations (see ``Spatial-opportunity null model'' in the Methods section).
By measuring deviations from the null expectation for each industry pair, we identify where daily mobility is associated with stronger or weaker inter-industry connections than nearby opportunities would predict. \par

Exposure deviations from spatial expectations vary systematically with economic connectedness (Figs.~\ref{fig:fig3}b--c).
We group industry pairs by skill relatedness or occupational similarity at the five-digit level and by Product IO connectedness at the two-digit level. We use seven quantile groups for $O$ and $I$. For $R$, we group zeros and ones separately and divide intermediate scores into five quantiles.
Pair-level deviation is positively associated with skill relatedness (Spearman $\rho$=0.140, Holm-adjusted $p=0.006$, the smallest attainable value with 999 rewires) and Product IO connectedness (Spearman $\rho$=0.107, Holm-adjusted $p$=0.016), while occupational similarity shows a small negative association (Spearman $\rho$=-0.032, Holm-adjusted $p$=0.028).
All groups in Fig.~\ref{fig:fig3}b have negative median deviations, indicating that most pairs with non-zero deviations receive less exposure than spatially expected. These deficits tend to be smaller for pairs with greater skill relatedness or stronger Product IO connectedness. \par

\subsection*{Places are ranked differently in knowledge exposure}

The preceding results show that mobility exposure follows several forms of economic connection, with spatial deviations positively associated with skill relatedness and Product IO connectedness.
We next ask whether mobility changes which urban places appear well connected after accounting for the total eligible exposure received by each destination cell. 
This allows us to distinguish the connected knowledge exposure implied by nearby employment opportunities from that of daily mobility. 
The added value lies in identifying discrepancies: places with high connected exposure through observed visits but lower connected exposure under the spatial-opportunity null model, and places showing the opposite pattern. 
Such discrepancies indicate where mobility changes the geography of potential knowledge encounters that may support learning, innovation and socio-economic development. \par

For each destination, we divided the knowledge exposure by its eligible cross-industry exposure mass and compared its percentile rank under work-related visits with its rank under spatial opportunity.
The comparison used five-digit skill relatedness and occupational similarity and two-digit Product IO connectedness, with separate eligible pair coverage for each measure.
For skill relatedness, the two rankings were moderately correlated (Spearman $\rho=0.377$), yet the median destination moved by 18.8 percentile points.
Their highest quintiles overlapped partly (Jaccard overlap $=0.230$): 122 destinations (12.6\%) ranked in the highest quintile under work-related visits but outside it under spatial opportunity. \par

\begin{table}[!ht]
\centering
\caption{\textbf{Destinations ranked highly through mobility but not spatial opportunity.}
HL denotes cells in the highest mobility-based quintile but outside the highest spatial-opportunity quintile for each connection measure.
Shares use all cells eligible for the corresponding comparison; characteristics are medians with interquartile ranges in brackets.}
\label{tab:mobility-spatial-groups}
\small
\begin{tabular}{lrrrrr}
\toprule
Connection measure & \makecell{HL\\cells} & \makecell{HL share\\(\%)} & \makecell{Registered\\employment} & Workplaces & \makecell{Top-industry\\share (\%)} \\
\midrule
Skill relatedness & 122 & 12.6 & 120 [56--323] & 6 [3--9] & 64.7 [47.6--88.9] \\
Occupational connectedness & 127 & 11.7 & 140 [72--274] & 5 [3--9] & 62.8 [48.3--90.2] \\
Product IO connectedness & 136 & 12.6 & 115 [67--247] & 6 [3--10] & 66.8 [48.4--89.9] \\
\bottomrule
\end{tabular}
\end{table}

This mobility-high, spatial-low ranking group was also identified using occupational similarity and Product IO connectedness: 127 of 1086 eligible destinations (11.7\%) and 136 of 1081 (12.6\%), respectively (Table~\ref{tab:mobility-spatial-groups}).
Observed and spatial-expected rankings were moderately correlated for these measures (Spearman $\rho=0.466$ and $0.496$), with median absolute movements of 17.3 and 15.8 percentile points, respectively.
Across the three measures, these groups had median registered employment of 115--140 workers and five to six workplaces.
The measures identified partly different destinations: pairwise Jaccard overlaps between the mobility-only high-ranking groups ranged from 0.160 to 0.225. \par

\begin{figure}[!ht]
\centering
\begin{overpic}[width=0.9\textwidth]{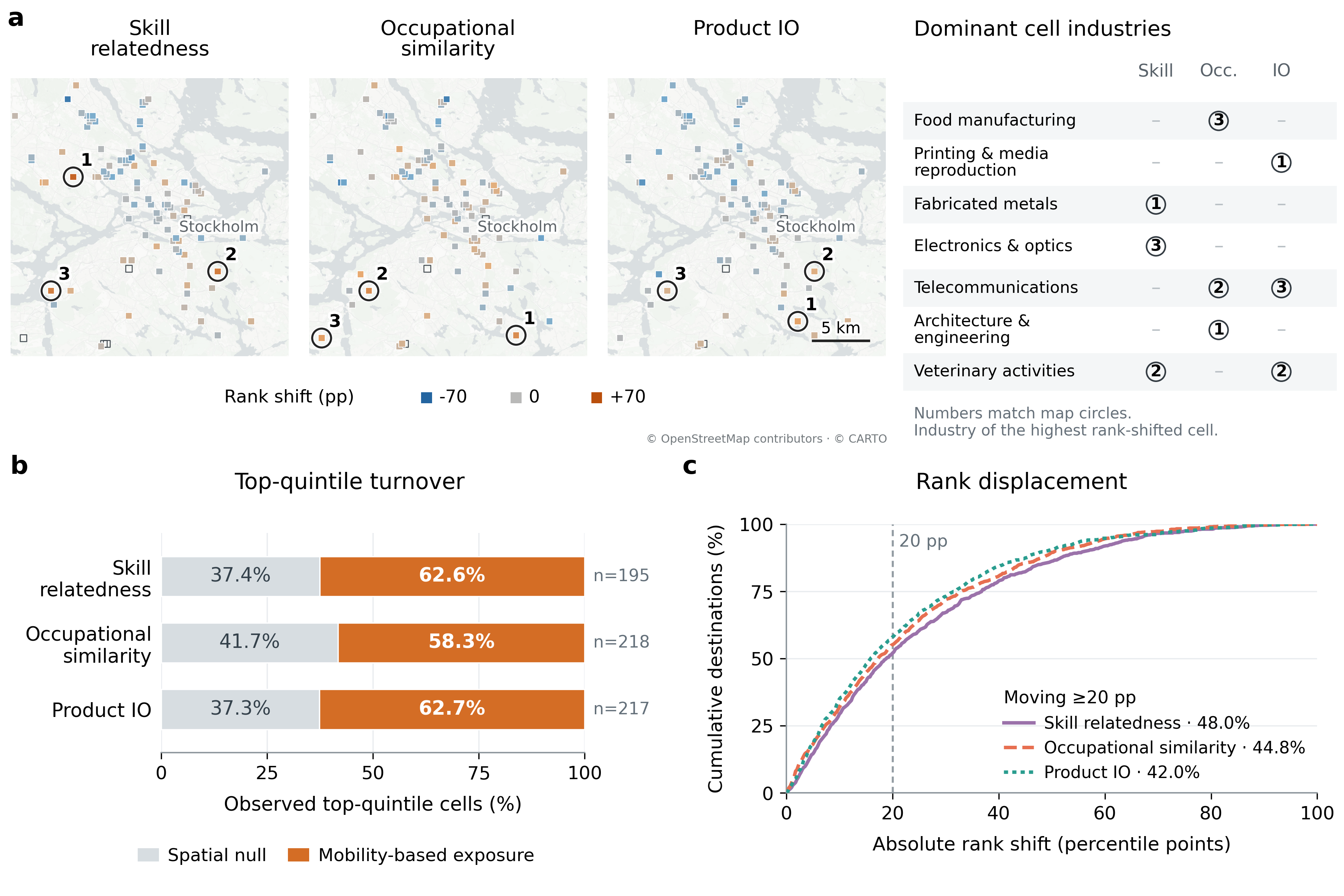}
\panelnotation{250}{28}{489}{FFFFFF}{\sffamily\fontsize{6}{7}\selectfont
\textcolor[HTML]{D7DDE1}{\rule{7pt}{4pt}} Also in spatial top quintile\quad
\textcolor[HTML]{D46D25}{\rule{7pt}{4pt}} Outside spatial top quintile}
\end{overpic}
\caption{\textbf{Daily mobility changes which destinations rank highly in connected knowledge exposure.}
\textbf{a}, National percentile-rank shifts under mobility relative to spatial opportunity, illustrated for Stockholm.
Squares mark 250\,m destination cells and are enlarged for visibility; orange indicates higher mobility-based rank and blue lower rank.
Circles identify the three positive-shift cell groups with the largest maximum rank shift in each map; adjacent positive-shift cells are grouped.
The matrix gives the dominant two-digit SNI division of the cell with the largest upward rank shift in each group, with numbers matching the map circles.
\textbf{b}, Composition of the mobility-based top quintile: grey denotes destinations also in the spatial-null top quintile, and orange those outside it.
Percentages use the mobility-based top quintile as the denominator; $n$ gives its cell count.
\textbf{c}, Cumulative distributions of absolute percentile-rank shifts across all eligible destinations.
The dashed line marks 20 percentile points; legend percentages give the shares moving by at least this amount.
Eligible national samples comprise 971, 1,086 and 1,081 destinations for skill relatedness, occupational similarity, and Product IO, respectively.}
\label{fig:fig4}
\end{figure}

The Stockholm examples illustrate how the largest upward rank shifts span different knowledge-intensive destinations (Fig.~\ref{fig:fig4}a).
Across Sweden, 62.6\%, 58.3\% and 62.7\% of destinations in the mobility-based top quintile lay outside the corresponding spatial-opportunity top quintile for skill relatedness, occupational similarity and Product IO, respectively (Fig.~\ref{fig:fig4}b).
Rank displacement extended beyond the highest-ranked group: 48.0\%, 44.8\% and 42.0\% of the final destinations moved by at least 20 percentile points, respectively (Fig.~\ref{fig:fig4}c).
Spatial opportunity alone would omit more than half of the destinations ranked in the highest quintile of mobility-based connected exposure, showing that geographical availability and realised work-related movement identify substantially different sets of highly connected places. \par

\section*{Discussion}

Daily mobility reveals a geography of knowledge exposure that differs from the availability of nearby workplaces.
Workers reach a broad range of industries through their work-related activities, but these connections are selective and economically structured.
Some of this structure remains after accounting for nearby destination opportunities, particularly for skill-related and production-linked industries.
These differences also change which places appear highly connected: more than half of the destinations in the highest mobility-based quintile fall outside the corresponding spatial-opportunity quintile.
Theories of urban buzz emphasise how face-to-face contact supports communication and learning, while proximity theory explains why geographical closeness alone is insufficient for knowledge exchange~\cite{storper2004buzz,boschma2005proximity}.
Our findings contribute to this discussion by measuring the knowledge environments reached through daily work-related activity spaces.
They show where mobility creates exposure opportunities, while leaving open whether this exposure leads to interaction, learning, or innovation. \par

The combination of broad exposure and selective connections helps explain what workers' activity spaces contribute to urban knowledge environments.
Mobility connects workers across industry boundaries, yet their destination portfolios are more concentrated than expected from the overall distribution of exposure.
Breadth therefore coexists with selection.
The related-variety literature distinguishes diversity among related activities, which may support knowledge spillovers, from diversity among unrelated activities, which may provide other regional benefits~\cite{frenken2007related}.
Our analysis extends this distinction from the industrial composition of regions to the industries reached through work-related activity spaces.
However, exposure diversity alone does not establish opportunities for useful learning.
Worker-flow skill relatedness provides a measure of transferable capabilities between industries~\cite{neffke2013skill}, while occupational similarity and Product IO describe different but complementary economic relationships.
Their different partner portfolios suggest that the knowledge environments reached through mobility should be interpreted through several forms of connectedness. \par

The spatial-opportunity comparison shows that inferred work-related activities are associated with patterns of knowledge exposure beyond what nearby workplace composition would expect under the spatial-opportunity null model.
Research on industrial coagglomeration has linked the spatial concentration of industry pairs to shared labour, input--output relationships and knowledge spillovers~\cite{ellison2010causes}.
This makes spatial sorting an important alternative explanation for the economic structure of observed mobility.
Against the local employment-weighted benchmark used here (spatial-opportunity null), greater skill relatedness and stronger Product IO connectedness are associated with smaller exposure deficits.
Occupational similarity follows a different pattern, with a small negative association with spatial deviation.
Industries with similar occupational compositions therefore do not necessarily receive greater exposure beyond this benchmark.
The contrast suggests that occupational resemblance, transferable skills, and production relationships capture different aspects of the connections made through daily mobility. \par

Places play different roles in workers' daily knowledge exposure.
Spatial opportunity alone would omit 58--63\% of the destinations ranked in the highest quintile of mobility-based connected exposure, after normalising connected exposure by eligible exposure mass.
A place can therefore appear well connected through its visitors even when nearby opportunities suggest a lower position.
The partly different destinations identified by the three connection measures further show that a place's position depends on the economic relationship being considered.
Assessments of local knowledge environments should therefore consider spatial opportunity alongside the connections made through daily activity spaces. \par

The knowledge-exposure measurement approach proposed in this study goes beyond static agglomeration and describes learning opportunities for workers at fine and national spatial scales.
App-based GPS data describe where devices spend time but contain little direct information about users' knowledge backgrounds.
Register data describe workers and workplaces in detail but do not capture their daily work-related visits.
Combining them through probabilistic profiles allows the knowledge composition of activity spaces to be studied without linking devices to identified register individuals.
Related research has used smartphone geolocations to estimate meetings between workers at different firms and examined their relationship with patent citations~\cite{atkin2022returns}.
Our approach addresses a complementary question: which knowledge-bearing environments workers reach, how economically connected these environments are, and how exposure differs from nearby spatial opportunity.
It separates the availability of destinations, the mobility that connects workers to them, and the economic connectedness of the industries involved. 
The comparison with the worker-flow, occupational, and Product IO networks examines whether the observed industry connections reflect established economic relationships while remaining distinct from them.
The spatial-opportunity comparison addresses another question: whether realised destination choices differ from nearby available opportunities.
Neither comparison alone establishes that the combined measure predicts future economic outcomes better than mobility-only or register-only measures.\par

Several limitations remain to be addressed.
A device's industry profile represents comparable register-observed workers rather than a verified individual background.
Likewise, visiting a 250\,m cell does not establish contact with its workers or exposure to every industry represented there.
Probabilistic profiles and cell-level destination compositions therefore leave uncertainty about the knowledge involved in any particular visit.
The register data also follow the mobility observations by one year, during which workplace locations, employment and industry composition may have changed.
The analysis is restricted to selected destinations dominated by manufacturing, ICT, finance, and professional, scientific and technical activities, so the findings cannot be assumed to describe all workplaces or sectors.
Departures from spatial opportunity are conditional on the nearest-neighbour, employment-weighted benchmark.
It does not account for every factor affecting visits, such as organisational ties, transport accessibility, or specific business needs, and the comparison does not identify a causal effect of mobility on learning.
Finally, the economic connection measures differ in resolution and pair coverage, which limits direct comparisons of their magnitudes. \par

The next question is whether these differences in exposure help explain subsequent knowledge exchange and economic outcomes.
Future studies could test whether mobility-based exposure predicts collaboration, worker flows, innovation, or industrial dynamics beyond what nearby workplace composition predicts.
Changes in accessibility or workplace locations could also help examine how exposure opportunities develop and whether workers use them.
Such work would connect the exposure measured here to the learning processes that motivate theories of agglomeration and economic development.
The present findings provide a starting point: understanding a place's knowledge environment requires observing both the opportunities around it and the work-related movements that connect people to it. \par

\section*{Methods}\label{sec:methods}

\subsection*{Measurement framework}
We combine app-based GPS data with administrative registers to measure opportunities for knowledge exposure through daily work-related visits.
The basic observation is a visit by a mobile device to a 250\,m workplace cell outside its usual workplace. 
The GPS data record device movements, while the registers describe the industries likely to be represented by the device's user and by workplaces at the destination.
Each observed visit therefore connects two industry distributions rather than two identified individuals. 
This distinction is important: we measure the knowledge environments reached through daily mobility, not verified interactions or learning. \par

To illustrate the logic, consider a hypothetical worker whose device has an inferred home, a usual workplace, and a work-related stop at another workplace area. 
We do not know the person's occupation or industry. 
Instead, we use the industry composition of comparable register-observed workers near the device's home and workplace to assign the device a probabilistic industry profile. 
We then use the registered workplaces at the visited cell to describe its industry composition. 
Combining these two profiles with the frequency and calibrated weight of the visit yields an exposure edge, which can be aggregated across visits, destinations, and industry pairs. 
The example is illustrative; the calculations retain uncertainty in both the visitor and destination profiles. \par

We use the resulting exposure in two complementary comparisons. 
First, we examine whether industry-pair connections seen through mobility correspond to skill relatedness, occupational similarity, and product input--output linkages, which describe different forms of economic connectedness. 
Second, we compare realised destinations with nearby employment-weighted alternatives to ask what observed mobility adds beyond local spatial opportunity. 
This spatial-opportunity null model is conditional on the observed visiting devices and their inferred profiles. \par

\subsection*{Data sources}

We combine app-based GPS data collected in Sweden in 2019 with Swedish administrative register data from 2020.
Processed mobile data provides device-level inferred home and workplace areas and the stops, i.e., locations where devices spent time doing activities above 15 min.
The register contains information on residents in Sweden, including their home and workplace coordinates at a 250 m grid level, SNI07 industry codes, education, occupation, establishment identifiers, and workplace employment.
The basic spatial unit for analysis is therefore a 250 m grid area. \par

\paragraph{App-based GPS data.}
We use anonymised app-based GPS data from approximately 1 million mobile devices in Sweden, collected between 1 June and 31 December 2019~\cite{liao2025effect}.
Stationary activities are identified using the Infostop algorithm~\cite{aslak2020infostop}, defining stops as locations where devices remain stationary for at least 15 minutes (detailed parameters can be found in Liao et al., 2025~\cite{liao2025effect}). 
For each device, we infer home as the location where stops begin between 8 p.m. and 8 a.m. on the most nights (minimum three), breaking ties by nighttime stop count. 
Workplace is inferred as the non-home location with stops overlapping 8 a.m. to 6 p.m. on the most weekdays (minimum three), breaking ties by cumulative dwell time within this period. 
All times are local.
Home locations are then assigned to DeSO (Demographic Statistical Areas) zones of Sweden, and inverse probability weighting is applied to account for spatial sampling bias in the GPS sample~\cite{liao2026diverse}.
In the present study, we start with the working-cohort devices, comprising 132,244 devices with home locations assigned to register-defined residential areas, and a total of 19.6 million detected stops lasting more than 15 min.
We define a work-related stop as a 30-minute to 4-hour weekday stop that falls within the device's inferred work-hour window (temporal patterns of being at the workplace) and outside its home and detected workplace cells. \par

\paragraph{Administrative register data.} 
We include all individuals with valid home area coordinates, and for industry-bearing analysis, we restrict to employed working-age individuals with valid workplace area coordinates and valid industry codes.
This strict working cohort contains 4.3 million individuals nationally and serves as the basis for device SNI07 profiles, register education and industry calibration margins, and workplace-cell destination profiles. \par

\paragraph{Worker flow 2019--2020.}
Worker flows are derived from the same register, linking individuals between the 2019 and 2020 annual records through pseudonymised person identifiers, with individual's industry coded as the five-digit SNI07 of their workplace. 
Among the 5.42 million individuals with an industry code in both years, we count a move when the code differs between the two years. 
This yields 939,668 moves, of which 16.4\% took place within the same employer, aggregated into national directed counts for 124,969 industry pairs across 802 SNI07 codes.
These counts are the input to the skill-relatedness matrix (see the section ``Skill-relatedness matrix'' of the Methods). \par

\paragraph{Product IO.}
Production linkages are based on domestic intermediate flows in two symmetric product-by-product input--output tables for Sweden: Statistics Sweden's tables for 2008--2016 (59 product groups) and Eurostat's \texttt{naio\_10\_cp1700} tables for 2010--2019 (65 CPA 2008 products), both in million SEK. 
Both tables use product classifications aligned with NACE Rev.~2, of which SNI07 is the Swedish version, so each two-digit SNI07 division (88 divisions) directly belongs to a product code.
Some product codes cover several divisions (19 Statistics Sweden codes and 15 Eurostat products), for example, food, beverages and tobacco products (SNI07 divisions 10--12). 
A flow from a code covering $m$ divisions to a code covering $n$ divisions is split equally over the $m \times n$ division pairs, without considering employment or output weights. 
Flows are then summed across years, without deflation, separately for each source (see the section ``Occupational and Product IO connectedness'' of the Methods). \par

\paragraph{Data ethics.}
Administrative register data were accessed and analysed within the secure LUNARC computing environment under project-specific access arrangements with Statistics Sweden (SCB). 
Researchers were bound by an SCB User Declaration prohibiting unauthorised access, transfer, storage, or disclosure of microdata.
The research team received anonymised app-based GPS data and had no access to direct personal identifiers.
The study did not link mobile devices to identified register individuals.
Instead, device knowledge profiles were inferred probabilistically from distributions among register-observed workers with similar home and workplace locations, and results were reported only as non-disclosive aggregates.
The study was conducted in accordance with the Swedish Ethical Review Act (2003:460) and the General Data Protection Regulation (EU) 2016/679 (GDPR). 
Given the nature of the data analysed, the study was exempt from ethical review under the Act. \par

\subsection*{Probabilistic device knowledge profile construction}
For each device $d$, we use its inferred home coordinate $h_d$ and workplace coordinate $\mathbf{x}^{\mathrm{work}}_d$.
We locate the home cell on the 250 m register grid.
Starting from the device's home cell, we grow a square buffer in 250 m Chebyshev rings.
Let $B_d$ denote the final set of grid cells in this home buffer.
We expand the buffer until it contains at least five registered residents with valid home coordinates and at least five eligible workers, up to a radius of 5 km.
Devices that fail either requirement within 5 km are excluded. \par

Let $\mathcal S_d$ be the set of candidate register individuals in $B_d$ who are aged 18--65, employed, have valid workplace coordinates, and have a valid SNI07 code.
For each candidate $r\in \mathcal S_d$, let $h_r$ be the individual's registered home coordinate, $\mathbf{x}^{\mathrm{work}}_r$ the registered workplace coordinate, $e_r$ the registered workplace employment count, and $s_r$ the individual's SNI07 code.
Distances below are Euclidean distances in metres. \par

Each register candidate receives a product weight with three components.
For a given device, the home component is Gaussian, $w_h(r)=\exp[-\lVert h_d-h_r\rVert^2/(2\sigma_h^2)]$ with $\sigma_h=500$ m.
The workplace component is a strict proximity gate, $w_w(r)=\mathbf{1}\{\lVert \mathbf{x}^{\mathrm{work}}_d-\mathbf{x}^{\mathrm{work}}_r\rVert\leq500\ \mathrm{m}\}$, where $\mathbf{1}\{\cdot\}$ is one if the condition holds and zero otherwise.
The employer-size component is $w_e(r)=\max(e_r,1)^{-1/2}$.
The resulting candidate weight is defined in Equation \ref{eq:device-candidate-weight}.
\begin{equation}
a_{dr} = w_h(r)\,w_w(r)\,w_e(r), \qquad r\in \mathcal S_d
\label{eq:device-candidate-weight}
\end{equation}

We retain devices with positive total candidate weight $\sum_{r\in\mathcal S_d}a_{dr}>0$. We calculate the effective number of candidates as

\begin{equation}
N^{\mathrm{eff}}_d =
\frac{\left(\sum_{r\in \mathcal S_d}a_{dr}\right)^2}{\sum_{r\in \mathcal S_d}a_{dr}^2}
\label{eq:device-effective-support}
\end{equation}
and impose no separate threshold on $N^{\mathrm{eff}}_d$. \par

For retained devices, the preliminary probability assigned to the SNI07 code $k$ is defined below.
\begin{equation}
q_d(k) =
\frac{\sum_{r\in \mathcal S_d}a_{dr}\,\mathbf{1}\{s_r=k\}}{\sum_{r\in \mathcal S_d}a_{dr}}.
\label{eq:device-sni-profile}
\end{equation}
The final profile $p_d$ retains up to five SNI07 codes with the highest $q_d(k)$ values and rescales their probabilities to sum to one.
Additionally, we also use $a_{dr}$ to estimate two-digit industry, education and occupation profiles, and to summarise age and employment income for debiasing the data (see the next section).

\subsection*{Debiasing mobile devices by post-stratification weights}
Post-stratification assigns one final weight to each device.
We keep devices with a knowledge profile and a DeSO inverse-propensity weight to correct for differences in residential coverage.
Two quality filters are then applied: devices with inferred home--work distance above 390 km (the 95th-percentile value from register data) are removed, as are devices whose home buffer has more than 15\% strict-register candidates living and working in the same cell.
The final cohort after these restrictions contains 69,622 devices. \par

Let $\mathcal{D}$ denote this kept device set and let $N=|\mathcal{D}|$.
For each device $d\in\mathcal{D}$, the prior weight $r_d$ is the DeSO inverse-propensity weight normalised so that $\sum_{d\in\mathcal{D}}r_d=1$.
The calibration targets are computed from the national strict working cohort: $\pi^{\mathrm{sni}}$ is the register marginal over 2-digit SNI07 sectors, and $\pi^{\mathrm{edu}}$ is the register marginal over the seven education levels.
For each device, we form the corresponding profile vector $x_d=(x^{\mathrm{sni}}_d,x^{\mathrm{edu}}_d)$ by concatenating its 2-digit SNI07 probabilities and education probabilities, and we write the concatenated register target as $\pi=(\pi^{\mathrm{sni}},\pi^{\mathrm{edu}})$. \par

The raw calibration weight $w^*_d$ is the maximum-entropy adjustment closest to the DeSO prior while matching the register margins:
\begin{equation}
\{w^*_d\}_{d\in\mathcal{D}}
=
\arg\min_{\{w_d\}}
\sum_{d\in\mathcal{D}} w_d\log\left(\frac{w_d}{r_d}\right)
\quad
\mathrm{s.t.}\quad
\sum_{d\in\mathcal{D}}w_d=1,\quad
\sum_{d\in\mathcal{D}}w_d x_d=\pi,\quad
w_d\geq0
\label{eq:poststrat-maxent}
\end{equation}
whose optimisation is solved in the dual with L-BFGS-B. \par

Exact calibration can place excessive mass on a small number of devices when a register sector has thin mobile support, so the final weight trims the raw solution.
Let $\tau=5$ be the cap on weight relative to the cohort mean.
The trimmed weight used downstream is
\begin{equation}
\widetilde{w}_d
=
N\,
\frac{\min(Nw^*_d,\tau)}
{\sum_{d'\in\mathcal{D}}\min(Nw^*_{d'},\tau)} .
\label{eq:poststrat-trim}
\end{equation}
where the scaling by $N$ makes $\sum_{d\in\mathcal{D}}\widetilde{w}_d=N$.
All downstream analyses use $\widetilde{w}_d$ when computing aggregated statistics.

\subsection*{Destination cell knowledge profile construction}
A destination cell $c$ is a 250 m grid square visited by at least one device during a work-related stop outside its own workplace cell, where at least 30 registered workers are present.
For each such cell, we construct an industry-mix vector $p_c$ that summarises the types of work that occur there. \par

Within a work cell $c$, each workplace $f$ carries its SNI07 code and its register headcount $L_f$.
The destination profile $p_c$ is the workplace-size-weighted share over SNI07 codes:
\begin{equation}
p_c(k) \;=\;
\frac{\sum_{f\in c}L_f\,\mathbf{1}\{\mathrm{SNI07}_f=k\}}
{\sum_{f\in c}L_f}
\label{eq:dest-profile}
\end{equation}

Each workplace cell also stores its dominant workplace (industry, employment size, and establishment identifier), along with summary measures of industry concentration. 
These metrics are used to identify cells with a clear industry profile. 
Of the 21,761 workplace cells, 18,643 satisfy the primary cleanness criterion that a single industry accounts for at least 30\% of workers.
Out of 18,643 destination cells, we retain those whose dominant workplace belongs to one of four private knowledge-intensive industries—manufacturing (C), information and communication (J), financial and insurance activities (K), or professional, scientific and technical activities (M) --- and that receive visits from at least three distinct devices.
This yields 1,174 destination cells, hosting 420,344 workers from 12,974 distinct workplaces in the 2020 register.

\subsection*{Skill-relatedness matrix}
The skill-relatedness matrix $R$ quantifies how closely two industries share workforce capabilities, following the revealed-relatedness approach of Neffke and Henning~\cite{neffke2013skill}.
The idea is that if workers frequently move between two industries, those industries likely require overlapping skills; if workers rarely move between them, the industries draw on different capabilities.
We estimate $R$ from national Swedish worker flows between SNI07 industries, using all individuals observed as employed in both 2019 and 2020 who changed industry between the two years (self-loops removed). \par

The raw input is a directed flow matrix $F$, where entry $F_{ij}$ counts the number of workers who moved from industry $i$ in 2019 to industry $j$ in 2020.
Because the direction of a job change does not affect the inference of shared skills, we sum both directions to obtain $F^{\mathrm{sym}}_{ij}=F_{ij}+F_{ji}$.
To suppress noise from industry pairs connected by only one or two movers, we zero out any cell with $F^{\mathrm{sym}}_{ij}<3$ before computing the null model. \par

We then ask whether each observed flow exceeds what random mixing would predict.
Under a configuration null that preserves each industry's total outflow, the expected flow between industries $i$ and $j$ is
\begin{equation}
\widehat F_{ij}=\frac{m_i\, m_j}{T_F},
\label{eq:expected-flow}
\end{equation}
where $m_i=\sum_j F^{\mathrm{sym}}_{ij}$ is the flow marginal of industry $i$ and $T_F=\sum_{ij}F^{\mathrm{sym}}_{ij}$ is the total flow mass.
The standardised residual measures how far the observed flow deviates from this expectation, scaled by the Poisson-like variance:
\begin{equation}
z_{ij}=\frac{F^{\mathrm{sym}}_{ij}-\widehat F_{ij}}{\sqrt{\widehat F_{ij}}}.
\label{eq:std-residual}
\end{equation}

Finally, we map the residual to a bounded relatedness score in $[0,1]$:
\begin{equation}
R_{ij}=\max\!\bigl\{0,\;2\,\Phi(z_{ij})-1\bigr\},
\label{eq:relatedness}
\end{equation}
where $\Phi$ is the standard normal cumulative distribution function.
This transform sends $z_{ij}=0$ (flow exactly as expected) to $R_{ij}=0$, increasingly positive residuals toward $R_{ij}=1$, and all negative residuals (industries between which workers move less than expected) to $R_{ij}=0$.
Negative associations are thus treated as absence of relatedness rather than anti-relatedness.
Diagonal entries are set to $R_{ii}=1$, so that same-industry exposure is always fully related by construction.

\subsection*{Occupational and Product IO connectedness}
Occupational connectedness uses national SNI07-by-three-digit-SSYK-2012 worker counts using the register data.
We retain industries with at least 30 workers and industry--occupation cells with at least three workers.
For industry $i$ and occupation $k$, positive occupational specialisation is:
\begin{equation}
u_{ik}=\max\left\{0,\log\left[\frac{n_{ik}/\sum_k n_{ik}}{\sum_i n_{ik}/\sum_{i,k}n_{ik}}\right]\right\}.
\end{equation}
Occupational connectedness $O_{ij}$ is the cosine similarity between these industry profiles at five- and two-digit resolutions. \par

For each source $s$ (Statistics Sweden or Eurostat), let $X_{ij}$ denote its intermediate flow from division $i$ to division $j$, with row and column totals $X_{i+}$ and $X_{+j}$ and grand total $T_X$. Suppressing the source index on flows and totals, we calculate
\begin{equation}
I^{(s)}_{ij}=\log\left[1+\frac{X_{ij}+X_{ji}}{X_{i+}X_{+j}/T_X+X_{j+}X_{+i}/T_X}\right].
\end{equation}
We assign a score of zero when the expected bilateral flow is zero. Within each source, we rank all distinct unordered division pairs by this score, assigning average ranks to ties, and divide by the number of pairs. Product IO connectedness $I_{ij}$ is the mean of the available source-specific percentile ranks.

\subsection*{Knowledge exposure construction}
Every work-related visit by a device to a destination cell outside its own workplace produces one exposure edge.
For device $d$ visiting destination cell $c$, let $v_{dc}$ be the number of visits observed during the study period (the visit recurrence weight) and $\widetilde{w}_d$ the trimmed post-stratification weight from Equation~\ref{eq:poststrat-trim}.
The total exposure on this edge is
\begin{equation}
A_{dc}=v_{dc}\,\widetilde{w}_d.
\label{eq:exp-total}
\end{equation}
This quantity captures how much weighted contact the device has with the destination, before considering what kind of knowledge either party carries. \par

We aggregate exposure at two levels for different analytical purposes.
At the \textit{destination-cell level}, we sum over all visiting devices to obtain the total incoming exposure each destination receives:
\begin{equation}
A_{c}=\sum_{d\in\mathcal{V}_c}A_{dc},
\label{eq:exp-cell}
\end{equation}
where $\mathcal{V}_c$ is the set of devices that visit cell $c$.
\par

To characterise the \textit{knowledge content} of exposure, we decompose each edge using the industry profiles of origin and destination together with the skill-relatedness matrix $R$.
The same-industry component measures how much the device's own industry mix overlaps with the destination's mix; the relatedness-weighted component further credits cross-industry overlap where $R$ indicates shared capabilities:
\begin{equation}
A^{\mathrm{same}}_{dc}=A_{dc}\;(p_d\cdot p_c),
\qquad
A^R_{dc}=A_{dc}\;(p_d^\top R\, p_c).
\label{eq:exp-same-R}
\end{equation}
We separate related cross-domain exposure from the less-related remainder by subtraction.
\begin{equation}
A^{\mathrm{cross}}_{dc}=A^R_{dc}-A^{\mathrm{same}}_{dc},
\qquad
A^{\mathrm{LR}}_{dc}=A_{dc}-A^R_{dc}.
\label{eq:exp-decomp}
\end{equation}
Because $R_{ii}=1$, $A^R_{dc}$ includes all same-industry exposure. For $i\ne j$, the fractions $R_{ij}$ and $1-R_{ij}$ of each contribution enter $A^{\mathrm{cross}}_{dc}$ and $A^{\mathrm{LR}}_{dc}$, respectively. A partially related pair can therefore contribute to both components.
We sum each component over visiting devices. 
The shares in Fig.~\ref{fig:fig2}e are $A^{\mathrm{same}}_c/A_c$ and $A^{\mathrm{cross}}_c/A_c$.

\subsection*{Industry exposure diversity and economic connectedness}

We construct a directed five-digit SNI07 exposure network:
\begin{equation}
M_{ij}=\sum_{d,c}A_{dc} p_d(i)p_c(j)
\label{eq:learning-Mij}
\end{equation}
where each device--destination pair contributes its visit count $v_{dc}$, post-stratification weight $\widetilde{w}_d$, origin probability $p_d(i)$ and destination share $p_c(j)$.
The network retains direction and same-industry links.
For the effective partner analysis, we retain 358 origins with $S_i=\sum_jM_{ij}\geq10$ and define $q_{ij}=M_{ij}/S_i$.
We measure exposure breadth by the effective number of partners
\begin{equation}
N_i=\exp\left(-\sum_jq_{ij}\log q_{ij}\right).
\label{eq:learning-diversity}
\end{equation}
For coarser destination resolutions we sum $M_{ij}$ over destination industries within each division or section before row normalisation, retaining five-digit origins.
At each resolution, we summarise effective partner counts by their median and 25th and 75th percentiles, giving each origin equal weight. \par

We classify each five-digit link as same industry, same division but different industry, same section but different division, or cross-section.
Network shares are each class's exposure mass divided by total exposure.
To assess concentration, we compare $M_{ij}$ with a directed independence benchmark preserving origin totals $S_i$, destination totals $D_j=\sum_iM_{ij}$, and total exposure $T_M$:
\begin{equation}
\widehat M_{ij}=\frac{S_iD_j}{T_M}
\label{eq:learning-independence}
\end{equation}
Row normalisation gives the expected effective partner count $\widehat N_i$.
We record whether $N_i<\widehat N_i$ for every origin and summarise concentration as $\sum_iS_i(N_i-\widehat N_i)/\sum_iS_i$.
After aggregating $M$ and $\widehat M$ to SNI-section pairs, we divide observed by expected exposure for each pair. \par

\subsection*{Spatial-opportunity null model}

We assess whether mobility connects economically related industries beyond nearby workplace opportunity by replacing observed destinations with employment-weighted draws from neighbouring cells.
Candidate destinations are the $K=20$ nearest other cells in the focal CJKM destination cohort defined above.
We identify neighbours from cell centroids using a $k$-d tree, exclude the device's own workplace and renormalise selection probabilities over the remaining candidates.
Each visit is rewired independently while retaining its device profile $p_d$ and post-stratification weight $\widetilde{w}_d$.
This preserves the visit cohort, origin profiles and total weighted exposure, while allowing its destination allocation to vary. \par

We relate spatial exposure deviations to worker-flow skill relatedness $R$, occupational similarity $O$ and Product IO connectedness $I$, defined above.
The comparisons use five-digit SNI07 industries for $R$ and $O$ and two-digit divisions for $I$, with industry probabilities aggregated accordingly.
Each dimension is evaluated on its available pairs within C, J, K and M, excluding identical-industry pairs.
Available zero-valued scores and pairs with no observed exposure are included. \par

For these symmetric connection measures, we combine directed exposure into undirected pair mass $W_{ij}=M_{ij}+M_{ji}$, using the exposure matrix defined in Equation~\ref{eq:learning-Mij}.
The raw pair deviation is
\begin{equation}
\Delta_{ij}=W_{ij}^{\mathrm{obs}}-\mathbb E_{\mathrm{sp}}[W_{ij}],\qquad i<j,
\label{eq:spatial-pair-deviation}
\end{equation}
where the null expectation is calculated analytically by replacing each observed destination profile with the employment-weighted mean profile of its eligible neighbours.
Positive and negative deviations indicate pair exposure above and below spatial expectation, respectively. \par

For each dimension, we calculate Spearman's correlation between its connection measure and $\Delta_{ij}$ across all eligible industry pairs.
For each association we generate 999 whole-network spatial rewires. Each one-sided Monte Carlo probability is the number of rewired correlations at least as extreme in that direction, plus one, divided by 1,000. We double the smaller probability, cap the result at one and apply Holm adjustment across the three measures. The smallest attainable adjusted $p$-value is therefore $3\times2/1{,}000=0.006$.

\noindent\textbf{Data availability}.
The Swedish register data and app-based GPS data used in this study are privacy-sensitive and cannot be publicly redistributed.
Access to the underlying data requires permissions from the relevant data provider and the register.

\noindent\textbf{Code availability}.
Analysis code, synthetic schemas, and aggregate non-disclosive outputs are available upon reasonable request, subject to licensing restrictions.

\noindent\textbf{Funding}.
Y.L. acknowledges funding support from Handelsbanken's Tore Browaldh Foundation.

\section*{CRediT authorship contribution statement}
\noindent\textbf{Yuan Liao:} Conceptualization, Methodology, Formal analysis, Writing -- review \& editing.\\
\textbf{Philipp Stark:} Conceptualization, Data curation, Writing -- review \& editing.\\
\textbf{Ola Hall:} Conceptualization, Writing -- review \& editing.\\
\textbf{Markus Grillitsch:} Conceptualization, Writing -- review \& editing.

\section*{Declaration of competing interest}
The authors declare that they have no known competing financial interests or personal relationships that could have appeared to influence the work reported in this article.

\section*{Generative AI statement}
The authors declare that generative AI was used in the creation of this manuscript.
Specifically, OpenAI Codex was used to assist with language editing, coding, data analysis, and manuscript editing. 
The authors reviewed and edited the resulting material and take full responsibility for the content of this article.

\renewcommand\refname{References}
\bibliography{bibliography_c}

\end{document}